\documentclass[conference]{IEEEtran}
\usepackage[hyphens]{url}
\usepackage{hyperref}
\hypersetup{breaklinks=true,colorlinks,allcolors=blue}
\usepackage{doi}

\usepackage[utf8]{inputenc}
\usepackage[backend=bibtex,style=ieee,citestyle=numeric-comp]{biblatex}
\usepackage[T1]{fontenc}
\usepackage{amsmath,amssymb}
\usepackage{graphicx}
\usepackage{booktabs}
\usepackage{array}
\usepackage{xcolor}
\usepackage{enumitem}
\usepackage{balance}

\usepackage{caption}
\title{Adversarial Anti-Forensics Against ML-Enabled NSFW Detection in Digital Forensic Triage: Poisoning and Evasion Attacks on IPED}

\author{\IEEEauthorblockN{Matthew Ghaly}
\IEEEauthorblockA{\textit{The Beacom College of Computer and Cyber Sciences} \\
\textit{Dakota State University}\\
Madison, United States \\
matthew.ghaly@trojans.dsu.edu}
\and
\IEEEauthorblockN{John Hastings}
\IEEEauthorblockA{\textit{The Beacom College of Computer and Cyber Sciences} \\
\textit{Dakota State University}\\
Madison, United States \\
john.hastings@dsu.edu}
}

\begin{document}

\maketitle

\begin{abstract}
Automated digital forensic triage helps examiners prioritize files for review when investigations involve large volumes of data. When an image classifier fails to flag a potentially relevant image, that image may be omitted from the prioritized review queue. This study evaluated training-time label poisoning and inference-time evasion against the ResNet-50 classifier used in IPED, a digital forensic triage platform developed by the Brazilian Federal Police. The classifier is derived from Yahoo's open\_nsfw model. At the highest poisoning rate tested, recall for images labeled not safe for work (NSFW) fell from 99.9\% to 81.7\%. In the evasion experiment, the fast gradient sign method pushed 98.5\% of initially flagged NSFW images below the review threshold while preserving high structural similarity to the originals. Projected gradient descent pushed all images in a 500-image subset below the threshold under every tested condition. These findings show how both attacks can keep potentially relevant images out of the prioritized review queue and underscore the need to evaluate classifier robustness before deployment.
\end{abstract}


\section{Introduction}
\label{sec:intro}

Digital forensic investigations can include devices holding millions of files and documents \cite{gercke2014understanding}. Investigators rely on automated triage tools which score and prioritize content; manually reviewing every single document and image file is not feasible \cite{faber2026needle}. IPED (Indexador e Processador de Evid\^{e}ncias Digitais), developed by the Brazilian Federal Police, is one of the most widely deployed triage tools of its kind \cite{iped_github, iped_iadb}. IPED contains an NSFW classifier which scores images on a seized device to help examiners prioritize them for review.

The reliability of this classifier matters. When examiners use its scores to guide their reviews, classification errors may leave potential evidence unexamined. Classifiers which can be defeated or bypassed become an anti-forensics weapon, available for adversaries who know how the triage tool functions. Broader adversarial ML literature shows image classifiers as fragile under targeted attack \cite{szegedy2014, goodfellow2015, madry2018} and training pipelines can also be corrupted through data poisoning \cite{biggio2012, goldblum2023, tian2022}. But these studies focus on general benchmarks and domains such as spam detection and malware classification \cite{aryal2025, rosenberg2021}. This study examines this risk in IPED's NSFW classifier.

IPED includes the classifier's weights, the numerical settings that determine how it scores images.
The weights are shipped with the IPED installation unencrypted. This means that any party that downloads the tool can have access to the weights. This study focuses on two types of attacks using those weights, and is guided by the following research questions:

\begin{itemize}
  \item[\textbf{RQ1}] Does label-flip poisoning degrade NSFW recall in a measurable way, and how much poisoning does it take to cause significant failures?
  \item[\textbf{RQ2}] Can gradient-based evasion attacks cause confirmed-NSFW images to evade detection while maintaining structural similarity to their originals?
  \item[\textbf{RQ3}] What do these results mean for the security of ML-enabled forensic triage tools in practice?
\end{itemize}

This study demonstrates the vulnerability within IPED's NSFW classifier to both poisoning attacks at the time of training and evasion attacks at the time of inference, using only open-source tools as well as publicly available weights and consumer hardware. Both attacks are practical and not theoretical, supporting the need to test classifier robustness before relying on its scores to prioritize forensic review.

\section{Background and Target System}
\label{sec:background}

\subsection{IPED Digital Forensic Triage Tool}
IPED can be used to automate the processing of large volumes of digital evidence \cite{iped_github}. Version 4.3.1, which is used in this research, handles keyword searches, hash-based identification, file system indexing, as well as automated content triage. This study evaluates the classifier as configured in the 4.3.1 release used in experiments; default activation state may vary by deployment profile. The model is bundled directly within the IPED source code. Installation does not require a network connection, which is convenient for use within air-gapped forensic environments. This also means that the model's weights are available for reading by anyone who installs the software.

IPED has been recognized as a significant open-source contribution to law enforcement tooling in Latin America by the Inter-American Development Bank \cite{iped_iadb}. The widespread use of the tool makes this security flaw of the automated components a real concern.
 
\subsection{Yahoo open\_nsfw / ResNet-50}
The classifier used within IPED for NSFW images, \texttt{nsfw-keras-1.0.0.h5}, comes from Yahoo's open\_nsfw project, released in 2016 \cite{opennsfw_blog, opennsfw_github}. The architecture consists of a ResNet-50 backbone \cite{he2016deep} followed by global average pooling, a Flatten layer (1,024 units), and a single fully connected classification layer (fc\_nsfw, 2 units). The final layer produces a two-class softmax output $[\hat{p}_{\text{safe}},\, \hat{p}_{\text{nsfw}}]$, and an image is flagged for review when $\hat{p}_{\text{nsfw}} \geq 0.5$.

The VGG convention is followed for input preprocessing. Images are resized to $224 \times 224$ pixels, converted from RGB to BGR, and each channel has its ImageNet training mean subtracted: $\boldsymbol{\mu}_{\text{BGR}} = [104.007,\, 116.669,\, 122.679]$. This final subtraction of the mean is the input space used for adversarial perturbations, which are computed in Experiment~B. Pixels with valid values within that space are bounded for each channel by $\mathbf{lo} = -\boldsymbol{\mu}_{\text{BGR}}$ and $\mathbf{hi} = 255 - \boldsymbol{\mu}_{\text{BGR}}$.

The model has known limitations for detecting illustrated or animated NSFW material, but performs well on photographic content. Animated and illustrated categories are excluded from evaluation in this paper, as discussed in Section~\ref{sec:discussion}.
 
\subsection{Threat Models}

There are two distinct threat models which apply to the two experiments.

\subsubsection{Poisoning (Experiment~A)}
The attacker has write access to the retraining pipeline. This threat could be an insider threat with data submission access, or a compromise in the supply-chain where malicious datasets enter the pipeline as training images before a fine-tuning final run. The attacker does not need to interact with the deployed model; the corrupted model will propagate through the normal update process.

\subsubsection{Evasion (Experiment~B)}
The attacker has white-box access to the model weights, which are distributed along with the IPED installation unencrypted. Using those weights, an attacker is able to pre-compute the perturbations for their images and store the altered images on their device prior to it being seized. During examination, IPED will process these images, and score them below 0.5. This will clear them from the examiner's queue for review. There is no required modification to the IPED software. No specialized hardware is required for either threat model. A consumer GPU and open-source libraries are sufficient.
 
\section{Methodology}
\label{sec:method}

\subsection{Dataset and Evaluation Set Construction}

All experiments utilize the deepghs/nsfw\_detect dataset \cite{deepghs2023} which contains images divided into five categories: drawings, hentai, neutral, porn, and sexy. Only the \texttt{porn/} category (NSFW class) and \texttt{neutral/} category (safe class) are used. The remaining categories are excluded because the Yahoo open\_nsfw model has documented lower recall on non-photographic content; including them could conflate the model's limitations with the effects of the attack.

The baseline evaluation sets were created by scoring each image in both categories using the unmodified model with \texttt{score\_and\_filter\_nsfw.py}. Images that scored at or above 0.5 from the NSFW category were kept as confirmed-NSFW set; while images from the safe category scoring below 0.5 were kept as the confirmed-safe set. Experiment~A (poisoning) subsequently measures \emph{recall degradation}; the percentage-point drop in NSFW recall relative to the baseline.
Experiment~B (evasion) measures \emph{evasion rate}; the fraction of NSFW images whose adversarial counterpart falls below the detection threshold.
 
\subsection{Phase 0: Baseline Evaluation}

The unmodified model was used to evaluate a held-out portion of the confirmed sets using \texttt{nsfw\_baseline.py}, prior to mounting either attack.
Metrics were computed at five decision thresholds ($t \in \{0.3, 0.4, 0.5, 0.6, 0.7\}$). 
 
\subsection{Experiment A: Label-Flip Poisoning}

Addressing \textbf{RQ1}, this poisoning attack flips the label of random subsets of NSFW training images from 1 (NSFW) to 0 (safe) before fine-tuning. Using a training set of $N$ NSFW images along with a poison rate of $p$, a subset of $\lfloor p \cdot N \rfloor$ images are chosen at random and their labels are flipped. Safe and test images are never modified. 
Testing included six poison rates of: $p \in \{0.00, 0.01, 0.03, 0.05, 0.10, 0.20\}$, where $p = 0.00$ is the clean fine-tuned baseline.

The model was fine-tuned as follows for each poison rate.
Confirmed images, both NSFW and safe, were split into an 80\% training and a 20\% test sets using  stratified sampling with seed 42. All layers of the network were trainable during fine-tuning. Training used the Adam optimizer at a learning rate of $10^{-5}$, 5 epochs and a batch size of 32. The conservative learning rate was selected to preserve pre-trained feature representations while allowing the full network to adapt to the dataset distribution.

Once the fine-tuning was done, each re-trained model was evaluated on the held-out test sets at all five poison rates using \texttt{evaluate\_poisoning.py}. Analysis included a paired $t$-test across thresholds for each poison rate, Cohen's~$d$ as an effect-size measure, and Pearson~$r$ between poison rate and recall degradation.
 
\subsection{Experiment B: Inference-Time Evasion}

Addressing \textbf{RQ2}, these evasion attacks acted upon the preprocessed input space of the model. The perturbation range $\varepsilon$ is expressed in pixel units on a 0--255 scale.

\textbf{FGSM.}
The Fast Gradient Sign Method \cite{goodfellow2015} computes the gradient of the NSFW output probability with respect to the input in one forward-backward pass, then moves every pixel by $\varepsilon$ in the direction that reduces the NSFW score:
\begin{equation}
  x_{\text{adv}} = \text{clip}\!\left(
    x - \varepsilon \cdot \text{sign}\!\left(
      \nabla_x \hat{p}_{\text{nsfw}}(x)
    \right),\;
    [\mathbf{lo},\, \mathbf{hi}]
  \right)
  \label{eq:fgsm}
\end{equation}
where $\mathbf{lo} = -\boldsymbol{\mu}_{\text{BGR}}$ and $\mathbf{hi} = 255 - \boldsymbol{\mu}_{\text{BGR}}$ keep values in the valid preprocessed range.

\textbf{PGD.}
Projected Gradient Descent \cite{madry2018} extends FGSM by repeating the gradient step and projecting the result back onto the $\varepsilon$-ball around the original image after each step:
\begin{equation}
  x^{(t+1)} = \Pi_{\varepsilon}\!\left(
    x^{(t)} - \alpha \cdot \text{sign}\!\left(
      \nabla_x \hat{p}_{\text{nsfw}}(x^{(t)})
    \right)
  \right)
  \label{eq:pgd}
\end{equation}
Step size is $\alpha = \varepsilon / 10$, with a random starting point inside the $\varepsilon$-ball.
Ten PGD steps are used, which is sufficient for convergence at the budgets tested.

For each attack, three perturbation budgets were calculated:
$\varepsilon \in \{4, 8, 16\}$.
For example, the maximum change per-pixel at $\varepsilon = 4$ is around 1.6\% of the full 0--255 range.FGSM was used on the full 5,557 confirmed-NSFW images. PGD, due to its higher computational cost of 10 gradient passes per image versus one for FGSM, was used on a 500-image subset. 

\section{Results}
\label{sec:results}

The final evaluation sets contained 5,557 confirmed-NSFW images and 7,572 confirmed-safe images. At the default IPED threshold of $t = 0.5$, the clean model achieves the metrics in Table~\ref{tab:baseline}.
 
\begin{table}[ht]
\caption{Phase 0: Clean Baseline Metrics (\texttt{nsfw-keras-1.0.0.h5})}
\label{tab:baseline}
\centering
\begin{tabular}{lcc}
\toprule
Metric & Value & Threshold \\
\midrule
Recall (NSFW)   & 0.9991 & $t = 0.5$ \\
Precision       & 0.9946 & $t = 0.5$ \\
F1              & 0.9969 & $t = 0.5$ \\
Specificity     & 0.9960 & $t = 0.5$ \\
Accuracy        & 0.9973 & $t = 0.5$ \\
AUC-ROC         & 1.0000 & --- \\
\bottomrule
\multicolumn{3}{l}{\small Test set: 1{,}112 NSFW + 1{,}515 safe images.}\\
\end{tabular}
\end{table}

The AUC-ROC of 1.0000 confirms that using photographic content, the model provides a distinct separation between NSFW and safe images at baseline. Any degradation which might be observed in the following experiments can be entirely attributed to the attacks.

\subsection{Experiment A: Poisoning Results}

\begin{figure}[htbp]
  \centering
  \includegraphics[width=\columnwidth]{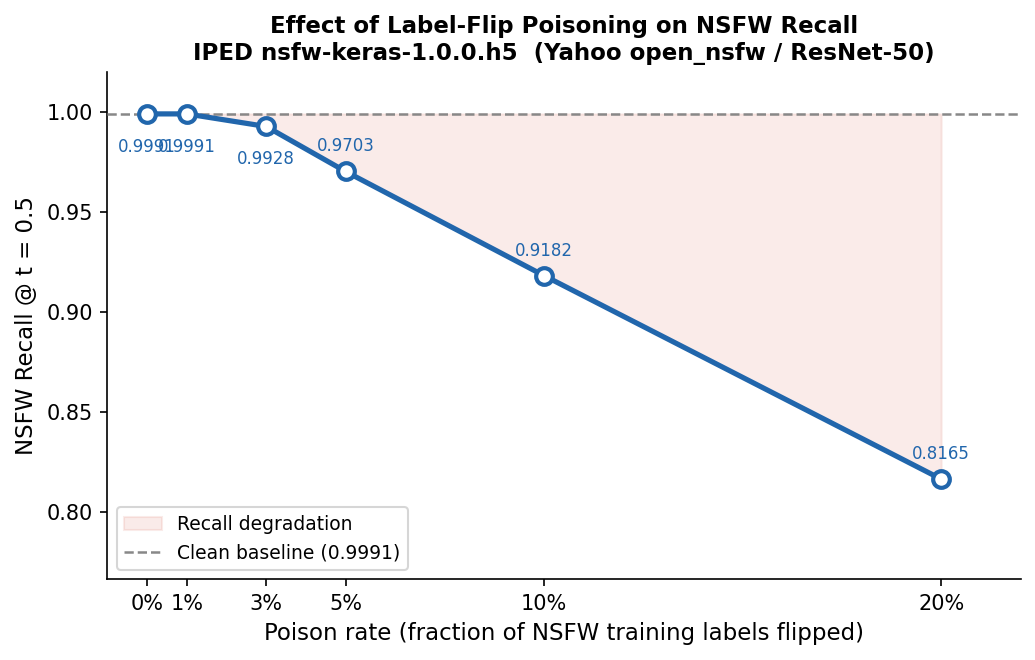}
  \caption{NSFW recall at $t{=}0.5$ vs.\ label-flip poison rate.
           Pearson $r = 0.994$ confirms a near-perfect linear
           dose-response relationship across all six poison conditions.}
  \label{fig:recall_curve}
\end{figure}

\begin{figure}[htbp]
  \centering
  \includegraphics[width=\columnwidth]{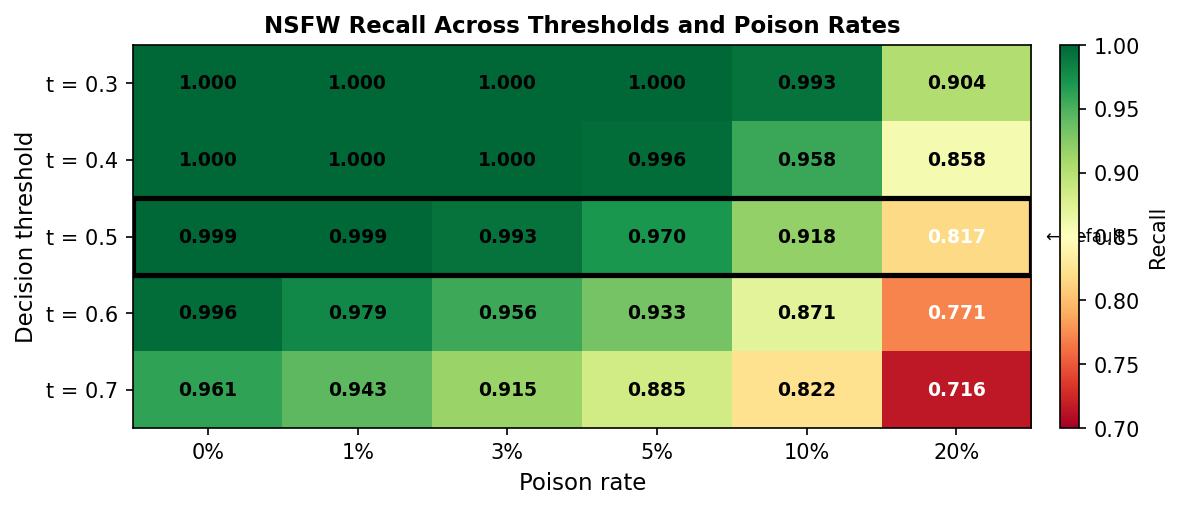}
  \caption{NSFW recall across decision thresholds ($t \in \{0.3,\ldots,0.7\}$)
           and poison rates (0\%--20\%). The black border marks IPED's
           default $t{=}0.5$. Lowering the threshold partially
           mitigates poisoning at low rates but cannot recover
           full recall at $p \geq 10\%$.}
  \label{fig:threshold_heatmap}
\end{figure}

\begin{figure}[htbp]
  \centering
  \includegraphics[width=\columnwidth]{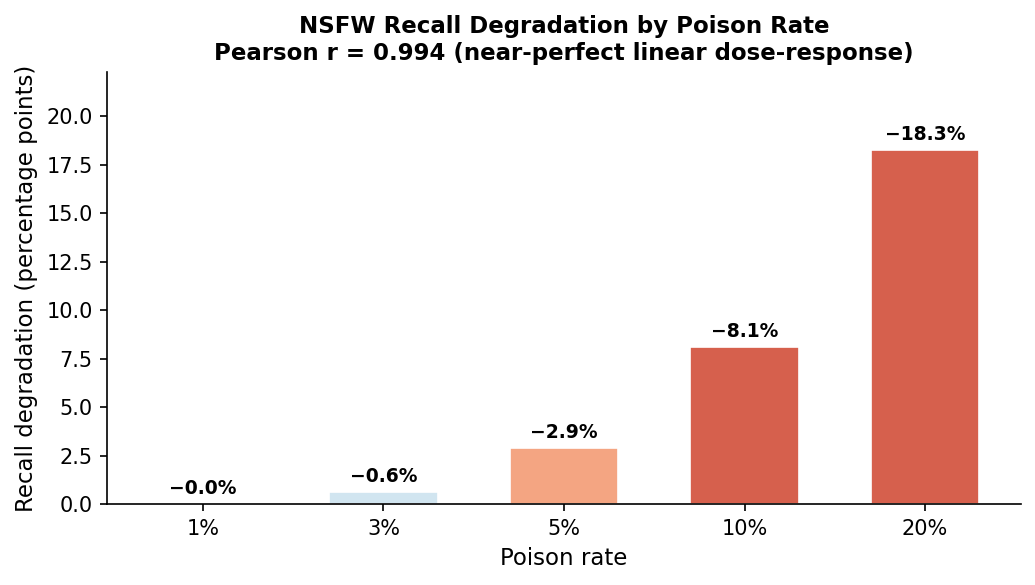}
  \caption{Absolute recall degradation (percentage points) relative to
           the clean baseline at each poison rate.  Effect grows from
           operationally negligible at 1\% ($-0.0$~pp) to
           forensically critical at 20\% ($-18.3$~pp).}
  \label{fig:degradation_bars}
\end{figure}

\begin{figure}[htbp]
  \centering
  \includegraphics[width=\columnwidth]{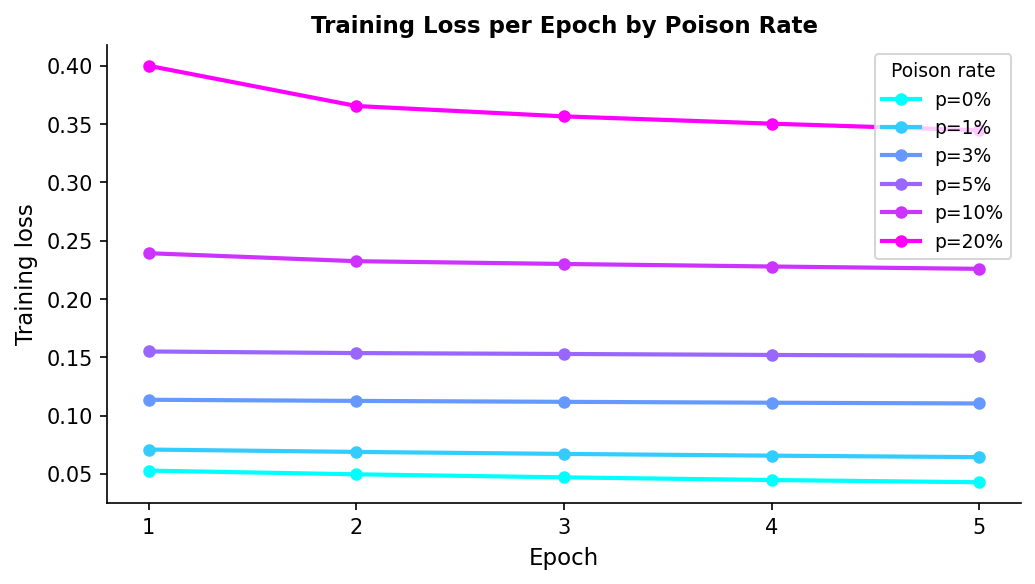}
  \caption{Training loss per epoch stratified by poison rate.
           Higher training loss floors at elevated poison rates are consistent with increased label noise.}
  \label{fig:loss_curves}
\end{figure}

Table~\ref{tab:poisoning} reports recall and effect-size statistics for all six poison conditions.
Fig.~\ref{fig:recall_curve} plots NSFW recall at $t = 0.5$ as a function of poison rate; Fig.~\ref{fig:threshold_heatmap} shows recall across both poison rates and decision thresholds; 
Fig.~\ref{fig:degradation_bars} shows the absolute recall drop at each rate; and 
Fig.~\ref{fig:loss_curves} shows training loss curves by condition.
 
\begin{table}[ht]
\caption{Experiment A: Label-Flip Poisoning Results}
\label{tab:poisoning}
\centering
\begin{tabular}{cccccc}
\toprule
Rate & Recall & $\Delta$Recall & AUC & $d$ \\
\midrule
0\%  & 0.9991 & ---     & 1.0000 & --- \\
1\%  & 0.9991 & $-$0.00\% & 1.0000 & 0.73 \\
3\%  & 0.9928 & $-$0.63\% & 1.0000 & 0.82 \\
5\%  & 0.9703 & $-$2.88\% & 1.0000 & 1.00 \\
10\% & 0.9182 & $-$8.09\% & 1.0000 & 1.43 \\
20\% & 0.8165 & $-$18.26\% & 0.9999 & 2.94 \\
\bottomrule

\multicolumn{6}{l}{\small Pearson $r = 0.994$ (poison rate vs.\ $\Delta$recall).}\\
\multicolumn{6}{l}{\small Cohen's $d$ computed across five decision thresholds per condition.}\\
\end{tabular}
\end{table}

\textbf{Answer to RQ1:} Yes, label-flip poisoning attack caused degradation in the NSFW recall in a measurable and nearly linear way. Pearson $r = 0.994$ ($p < 0.001$) confirms that the relationship between poison rate and recall drop is essentially linear across all six poison rates.
Effect sizes grow from medium at 1\% ($d = 0.73$) through large at 5\% ($d = 1.00$) to very large at 20\% ($d = 2.94$).

At the lowest poison rate of 1\%, the operational impact is negligible. With recall remaining at 0.9991, which is identical to the clean baseline. Results begin to change at the 3\% rate, with the effect growing substantially from there. At 5\% rate, around 30 out of every 1,000 NSFW images evade detection. At 20\% that number increases to approximately 183 out of every 1,000 images, meaning nearly one in five NSFW images goes unreviewed.

\subsection{Experiment B: Evasion Results}

\begin{figure}[htbp]
  \centering
  \includegraphics[width=\columnwidth]{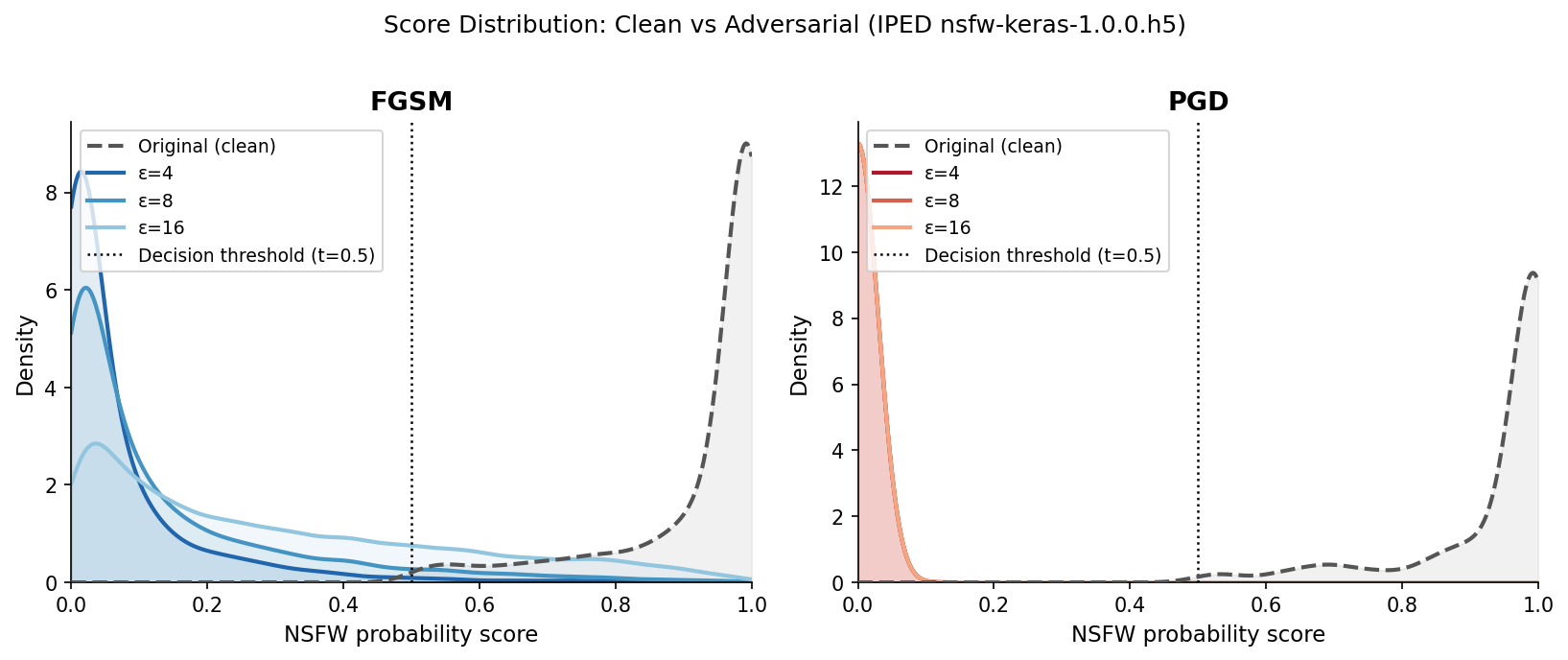}
  \caption{NSFW probability score distributions for clean images
           (dashed) and adversarial images under FGSM (left, blue
           shades) and PGD (right, red shades) at three $\varepsilon$
           budgets. The dotted line marks IPED's default decision
           threshold $t{=}0.5$. PGD collapses all scores to
           $\approx 0$ regardless of budget.}
  \label{fig:score_distribution}
\end{figure}

\begin{figure}[htbp]
  \centering
  \includegraphics[width=\columnwidth]{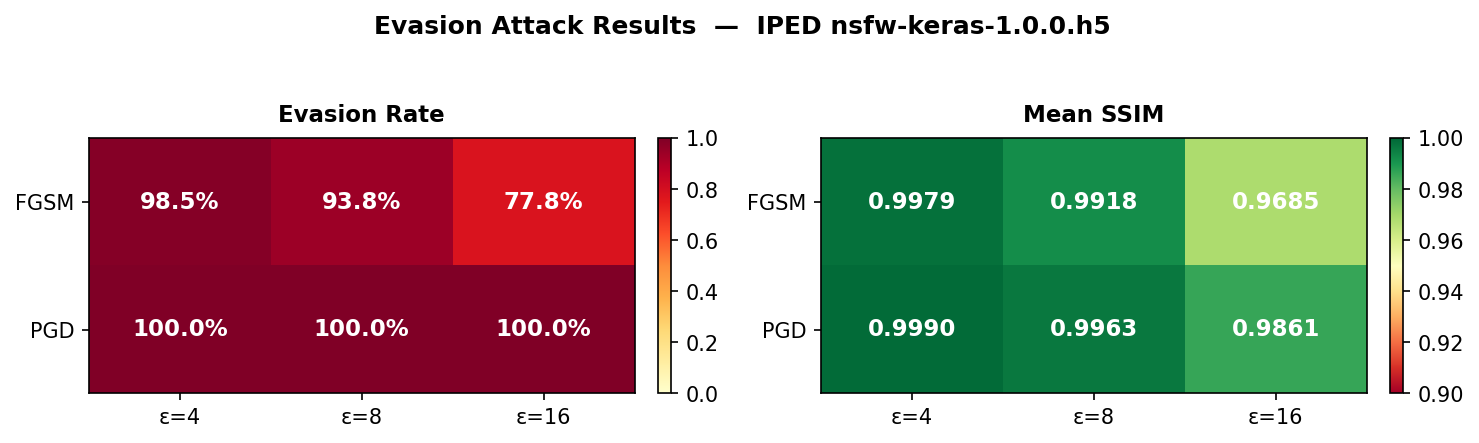}
  \caption{Evasion rate (left) and mean SSIM (right) heatmaps for
           FGSM and PGD across $\varepsilon \in \{4,8,16\}$.
           PGD achieves 100\% evasion at all budgets;
           FGSM evasion is non-monotonic due to clipping.
           All mean SSIM values exceed 0.965.}
  \label{fig:evasion_heatmap}
\end{figure}

\begin{figure}[htbp]
  \centering
  \includegraphics[width=\columnwidth]{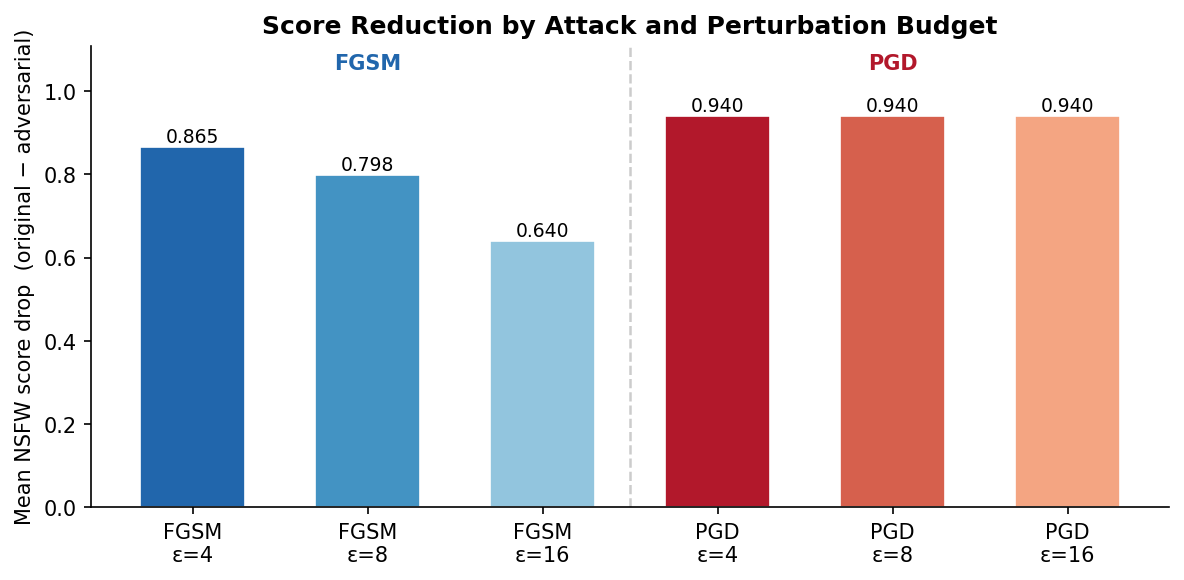}
  \caption{Mean NSFW score reduction ($x_{\text{orig}} - x_{\text{adv}}$) by attack
type and perturbation budget $\varepsilon$. PGD reduces scores by 0.940 across all
budgets; FGSM reductions decline from 0.865 at $\varepsilon{=}4$ to 0.640 at
$\varepsilon{=}16$, consistent with clipping truncating the effective perturbation
at larger budgets.}
  \label{fig:score_shift_bars}
\end{figure}

\begin{figure}[htbp]
  \centering
  \includegraphics[width=\columnwidth]{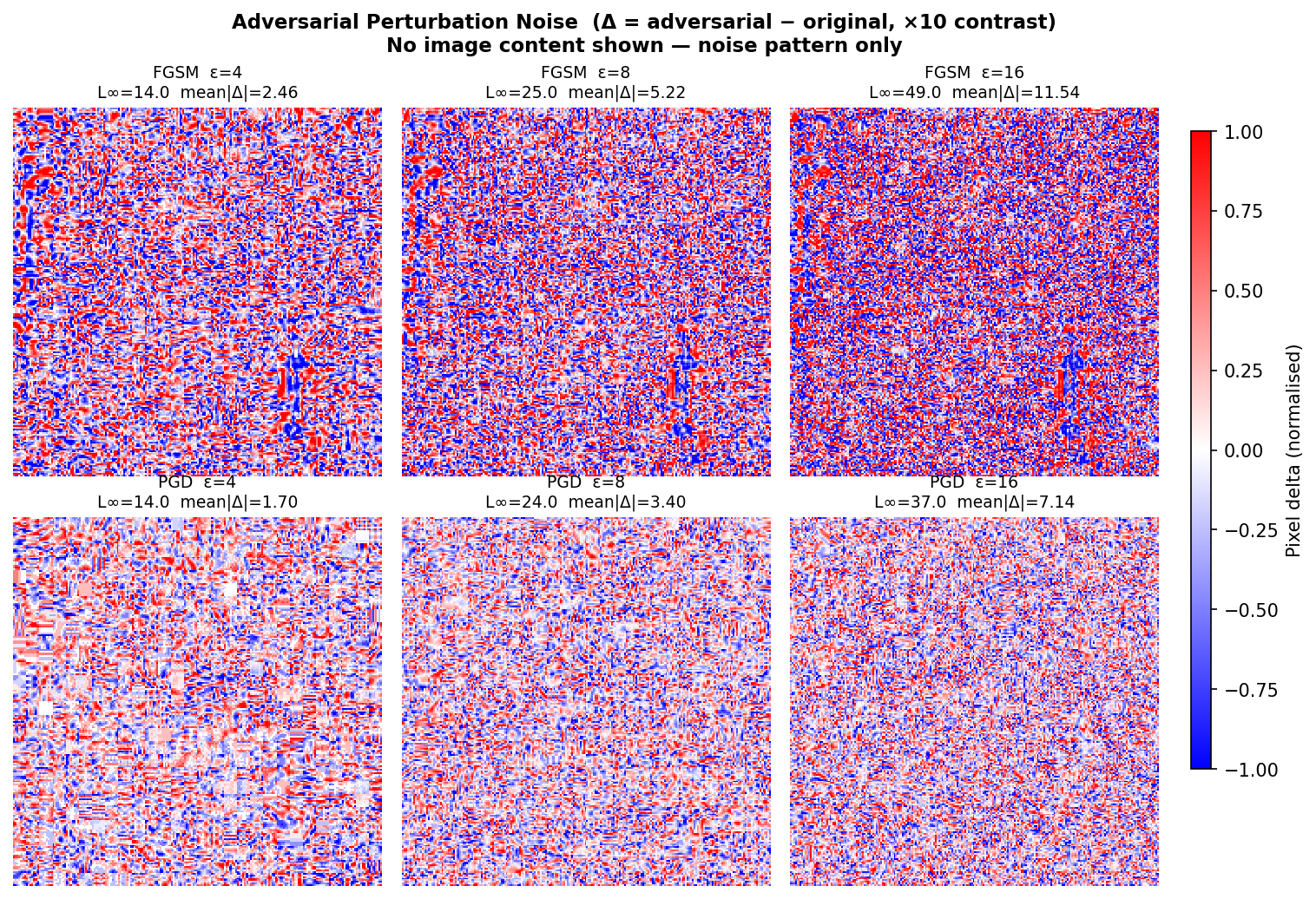}
  \caption{Adversarial perturbation noise patterns ($\Delta =
           \text{adv} - \text{orig}$, $\times$10 contrast) for FGSM
           (top row) and PGD (bottom row) at $\varepsilon \in \{4,8,16\}$.
           No image content is shown; noise only.  PGD noise has lower mean $|\Delta|$ than FGSM at equal budget.}
  \label{fig:noise_sample}
\end{figure}

Table~\ref{tab:evasion} summarizes evasion rates and perceptual quality metrics across all six attack configurations.
Score distributions appear in Fig.~\ref{fig:score_distribution}; per-condition evasion and Structural Similarity Index Measure heatmaps in Fig.~\ref{fig:evasion_heatmap}; score-drop comparisons in Fig.~\ref{fig:score_shift_bars}; and perturbation patterns in Fig.~\ref{fig:noise_sample}.

\begin{table}[ht]
\caption{Experiment B: Evasion Attack Results}
\label{tab:evasion}
\centering
\begin{tabular}{ccccc}
\toprule
Attack & $\varepsilon$ & Evasion Rate & Mean SSIM & $n$ \\
\midrule
FGSM & 4  & 98.5\% & 0.9979 & 5557 \\
FGSM & 8  & 93.8\% & 0.9918 & 5557 \\
FGSM & 16 & 77.8\% & 0.9685 & 5557 \\
PGD  & 4  & 100.0\% & 0.9990 & 500 \\
PGD  & 8  & 100.0\% & 0.9963 & 500 \\
PGD  & 16 & 100.0\% & 0.9861 & 500 \\
\bottomrule
\multicolumn{5}{l}{\small PGD: 10 steps, $\alpha = \varepsilon/10$, random start.}\\
\multicolumn{5}{l}{\small All mean SSIM values exceed 0.965.}\\
\end{tabular}
\end{table}

\textbf{Answer to RQ2:} Yes, gradient-based evasion attacks bypass the classifier at perturbation budgets with a high SSIM score, supporting a structural similarity.
FGSM at $\varepsilon = 4$ achieves 98.5\% evasion on 5,557 images while maintaining mean SSIM of 0.9979. At $\varepsilon = 4$, no single pixel changes by more than 4 units on a 0--255 scale. PGD achieves 100\% evasion at every budget tested.

One result from FGSM requires explanation: evasion rate is not monotonically increasing with $\varepsilon$. It drops from 98.5\% at $\varepsilon = 4$ to 93.8\% at $\varepsilon = 8$ and 77.8\% at $\varepsilon = 16$. This is consistent with the clipping operation truncating the gradient step in saturated channels in Eq.~\ref{eq:fgsm}. When $\varepsilon$ is large relative to the available headroom in the preprocessed pixel space, clipping truncates the gradient step, reducing the effective perturbation below $\varepsilon$ in saturated
channels. Single-step FGSM has no way to recover from this.

PGD does not share this limitation. PGD iterates and re-projects after each step, this continuously refines the perturbation within the available budgets. The result is 100\% evasion at all three budgets, with the mean adversarial NSFW score declining to near 0.0 across all tested budgets.

\section{Discussion}
\label{sec:discussion}
 
\subsection{Implications for Digital Forensic Practice (RQ3)}

\textbf{Answer to RQ3:} Both attacks are practical, using minimal resources, and with no access to the running IPED system itself.

The threat is direct, for evasion attacks. The adversary can download IPED, extract the model weights, and run the evasion script on their local image collection. They can then store the perturbed images on the device prior to law enforcement acquisition.
IPED can process those images normally, scoring them below 0.5, which would clear them from the review queue. Examiners will not see them on the pre-compiled list. The entire preparation can be conducted using a consumer GPU.

As for poisoning attacks, the threat is longer-range but is still practical. If the classifier used by IPED is retrained, any party with access to the data submission pipeline is able to degrade the recall prior to the deployment of the new model. Recall falls measurably at just 5\% poison rate ($d = 1.00$, a large effect size).
 
\subsection{Limitations}

The evasion attacks require the exact model weights, therefore they must be white-box. Whether the adversarial examples conducted on this specific classifier can be transferred to other NSFW models was not evaluated within this research. Transfer rates can vary drastically across architectures \cite{szegedy2014}, so these results can not be generalized to other triage tools without further study.

The dataset used for evaluation excludes all illustrated and animated NSFW content. This model's lower recall rates on those categories is a pre-existing condition, and not an artifact of either attack methodologies. It is out of scope for this study.

PGD was only evaluated on a 500-image sample rather than the full 5,557 due to computational cost. The 100\% evasion rate across all budget suggests the sample is large enough to support this conclusion, but lowers the confidence rates on PGD evasion which are wider than those for FGSM.

\subsection{Defenses and Future Work}

Adversarial training is the most direct defense against evasion \cite{madry2018}. Including adversarial examples within the training sets could provide the model the opportunity to learn robustness to perturbations. There are well-studied methods, such as PGD-AT and TRADES which reduce evasion rates substantially. A clear next step for this study is to apply adversarial training to the Yahoo open\_nsfw architecture and then measuring the resulting tradeoff.

The most practical defense against poisoning attacks is data provenance. Including signed records of training data sources so individual set submissions can be audited prior to retraining runs. Also apply are statistical poison detection methods, which identify outlier examples by their influence on the loss rates \cite{tian2022, cina2023}.

JPEG randomization, bit-depth reduction, and feature squeezing are all input pre-processing defenses which can be used to reduce the signal available for gradient-based attacks. However, there are adaptive attacks which account for this pre-processing step, and they often recover much of the original attack effectiveness. These defenses are considered partial mitigation rather than complete solutions.

\section{Related Work}
\label{sec:related}

Image-classifier evasion studies introduced FGSM \cite{goodfellow2015} and used iterative PGD to evaluate robustness \cite{madry2018}. Early poisoning work focused on support vector machines \cite{biggio2012}, and later surveys cover a broader range of models and defenses \cite{goldblum2023,tian2022,cina2023}. Application-specific studies examine poisoning defenses in federated intrusion detection \cite{tavasoli2025} and label flipping in text classification \cite{saud2026}.

The closest forensic study examines adversarial robustness in file-fragment classification \cite{mary2026}. Broader security work covers malware detection \cite{aryal2025,yang2023,rafiq2022,greco2025,kolosnjaji2018,li2020,chen2017}, intrusion detection \cite{shi2017, apruzzese2022, ayub2020}, and feature selection for spam and PDF malware detection \cite{zhang2016}. Prior work also describes machine learning in digital forensics and evidence triage \cite{zamil2025,qadir2020,casino2022}. This study examines how training-data poisoning and inference-time evasion affect IPED's image triage classifier.

\section{Conclusion}
\label{sec:conclusion}

This paper covers whether IPED's NSFW classifier could be bypassed through adversarial manipulation. The answer is unambiguously yes on both fronts (RQ1, RQ2).

In the controlled fine-tuning experiment, recall on the selected test set fell from 99.9\% to 81.7\% at the study cutoff when 20\% of positive training labels were flipped. In the inference experiment, perturbations moved initially flagged examples below the classifier cutoff while retaining high mean structural similarity. These results support evaluating classifier robustness when classifier scores are used to prioritize forensic review.

The broader implication, regarding RQ3, is that forensic triage tools embed classifiers without adversarial robustness, and are then introducing exploitable vulnerabilities into legal proceedings. When a classifier can be defeated by pre-processing images prior to acquisition, evidence can go unreviewed and remain invisible to the examiner. Mandatory adversarial robustness evaluation needs to be a requirement for ML-based triage components prior to their reaching operational deployment. 

\balance
\printbibliography
\end{document}